\pdfoutput=1
\documentclass[journal]{IEEEtran}

\usepackage{cite}              \usepackage{graphicx}
\usepackage{stfloats}            \graphicspath{{figures/}}
\usepackage{amsmath,amssymb}
\usepackage{empheq}             \usepackage{tikz}               \usetikzlibrary{backgrounds,calc}
\interdisplaylinepenalty=2500  \usepackage{array}
\usepackage{booktabs}
\usepackage{siunitx}
\usepackage{url}
\usepackage{algorithm}           \usepackage{algpseudocode}       \algrenewcommand\algorithmicrequire{\textbf{Input:}}
\algrenewcommand\algorithmicensure{\textbf{Output:}}

  \DeclareMathOperator{\sat}{sat}
                       \newcommand{\kronc}{\mathbin{\tilde{\otimes}}}           \tikzset{
  eqind/.style={draw=black!55, fill=black!8, dashed, dash pattern=on 1.2pt off 1pt,
                line width=0.3pt, rounded corners=1pt},
  eqadv/.style={draw=black!35, line width=0.3pt, rounded corners=1pt},
}
\newcommand{\eqbox}[2]{\tikz[baseline=(eqb.base)]{\node[inner sep=0pt, outer sep=0pt] (eqb) {$\displaystyle #2$};
    \begin{scope}[on background layer]
      \path[#1, overlay] ([xshift=-0.6pt, yshift=-1pt]eqb.south west)
                         rectangle ([xshift=0.6pt, yshift=1pt]eqb.north east);
    \end{scope}}}
\newcommand{\adv}[1]{\eqbox{eqadv}{#1}}
\newcommand{\ind}[1]{\eqbox{eqind}{#1}}
\newcommand{\eqrowL}[1]{\gdef\eqrowlhs{#1}\phantom{#1}}
\newcommand{\eqrowR}[2]{\tikz[baseline=(eqR.base)]{\node[inner sep=0pt, outer sep=0pt] (eqR) {$\displaystyle {}=#2$};
    \node[inner sep=0pt, outer sep=0pt, overlay, anchor=base east] (eqL) at (eqR.base west)
      {$\displaystyle \eqrowlhs$};
    \begin{scope}[on background layer]
      \path[#1, overlay]
        let \p1 = (eqL.south west), \p2 = (eqR.south east),
            \p3 = (eqL.north west), \p4 = (eqR.north east) in
        ({\x1-0.6pt}, {min(\y1,\y2)-1pt}) rectangle ({\x2+0.6pt}, {max(\y3,\y4)+1pt});
    \end{scope}}}
\newcommand{\indL}[1]{\eqrowL{#1}}
\newcommand{\indR}[1]{\eqrowR{eqind}{#1}}

\newcommand{\eqsample}[1]{\tikz[baseline=-0.6ex]\path[#1] (0,0) rectangle (3.4mm,2.1mm);}
\newcommand{\advsample}{\eqsample{eqadv}}
\newcommand{\indsample}{\eqsample{eqind}}
\makeatletter
\newcommand{\tabdash}{\tikz[baseline=0pt]\draw[line width=0.3pt, black!60, dash pattern=on 1.2pt off 1pt]
  (0,-\dp\@arstrutbox) -- (0,\ht\@arstrutbox);}
\makeatother

\usepackage{eso-pic}
\AddToShipoutPictureFG*{\AtPageLowerLeft{\makebox[\paperwidth]{\raisebox{5mm}{%
  \parbox[b]{\textwidth}{\centering\footnotesize This work has been submitted to the IEEE for possible publication.\\
Copyright may be transferred without notice, after which this version may no longer be accessible.}}}}}
\begin{document}
\bstctlcite{IEEEexample:BSTcontrol}  

\title{Limiter-Aware Exponential Integration Framework for Accelerated Large-Signal Simulation of Grid-Following and Grid-Forming Converters}

\author{Florian~Thomas~Strebl,
        Noah~Sippl,
        Andres~Tarraso-Martinez,
        Catalin~Gavriluta,
        and~Qianwen~Xu,~\IEEEmembership{}\thanks{F. T. Strebl is with the Power System Intelligence group, AIT Austrian Institute
        of Technology, Vienna, Austria, and also with the Department of Electric Power and
        Energy Systems, KTH Royal Institute of Technology, Stockholm, Sweden
        (e-mail: florian.strebl@ait.ac.at).}\thanks{Noah Sippl is with the Power System Intelligence group, AIT Austrian Institute
        of Technology, Vienna, Austria, and also with the Research Group Data Mining and Machine Learning, University of Vienna, Vienna, Austria.}\thanks{Andres Tarraso-Martinez is with Power Electronic and System Components at the AIT Austrian Institute of Technology, Vienna, Austria.}\thanks{Catalin Gavriluta is with Power System Intelligence at the AIT Austrian Institute of Technology, Vienna, Austria.}\thanks{Qianwen Xu is with the Department of Electric Power and Energy Systems at KTH Royal Institute of Technology, Stockholm, Sweden}}

\maketitle

\begin{abstract}
The proliferation of inverter-based resources changes not only the power system but also its modelling and analysis paradigms. 
Dynamic simulations have become ever more important, yet more challenging to solve due to inverter characteristics and problem size where existing approaches oftentimes fail.
Consequently, this paper proposes a framework for the accelerated large-signal simulation of full-order inverters. First, the device equations are exactly derived in quadratic-bilinear form.
Second, the limiters are represented by their commands and deficits which allows for efficient integration and avoids limiter approximations.
Third, the acceleration is obtained by employing exponential integration methods that propagate the stiff linear part exactly, allowing the solver time step to be set by the slowly varying nonlinear remainder.
Across control structures and test cases, a median speedup of $7.2\times$ for grid-following and $5.7\times$ for grid-forming inverters at median errors below $5\cdot10^{-4}$ is achieved compared to state-of-the-art stiff solvers, whereas approximating limiters leads to inaccuracies during large disturbances.
\end{abstract}


\IEEEpeerreviewmaketitle

\section{Introduction}\label{sec:introduction}

\begin{figure}[!t]
  \centering
  \includegraphics[width=0.92\columnwidth]{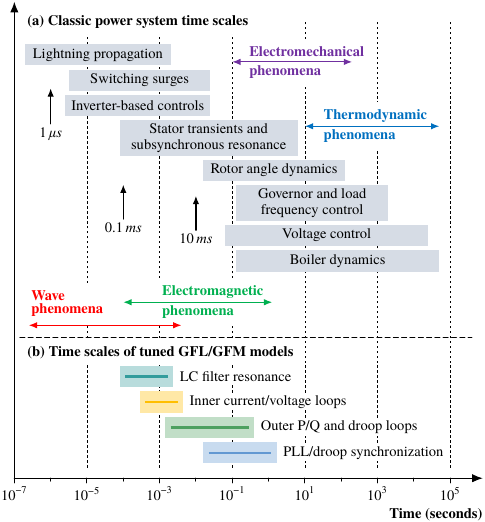}
  \caption{Classic power system time scales in (a) (adapted from \cite{hatziargyriou_definition_2021}) (b) time scales of the control loops of implemented IBR models obtained by sweeping the devices operating region spanning slow and fast modes.}
  \label{fig:timescales}
\end{figure}

\IEEEPARstart{T}{he} power system and its dynamics are changing rapidly. 
In order to gain resilience and reduce carbon emissions, large, central power plants are replaced by many decentralized renewable generating units interfaced to the grid via inverters, namely Inverter-Based Resources (IBR) \cite{hatziargyriou_definition_2021}.
Such changes massively alter the dynamic behaviour of the power system, and in order to understand, plan or safely operate under such circumstances, dynamic time-domain simulations (TDS) have become ever more important \cite{milano_foundations_2018}.
However, the changing power system fundamentally questions many well-established modelling paradigms and requires a careful revisit of that field \cite{hatziargyriou_definition_2021,lara_revisiting_2024,markovic_understanding_2021,jane-soneira_limitations_2026}.
For instance, Fig. \ref{fig:timescales} (b) depicts the time scales of modern grid-forming (GFM) and grid-following (GFL) IBRs in addition to the classic illustration in (a), leading to the conclusion that modern IBR controllers couple slow and fast time scales.
Consequently, it becomes harder to split the time scale and methods like Singular Perturbation Theory (SPT), the theoretical foundation for most model-order reduction (MOR) methods, are becoming increasingly hard to justify \cite{hatziargyriou_definition_2021}. 
Apart from the fact that modern IBR control algorithms lead to a so-called \textit{stiff} equation system that is harder to simulate, the computational cost of dynamic TDS also explodes along the \textit{state count} by introduction of many distributed assets that inevitably increase the number of the states to be represented.

To overcome this, a plethora of approaches has emerged that can essentially be categorized as follows.
First, by network level that is targeted (system, subnetwork or single unit), and second, which methodological strategy is employed, for example classic MOR or more modern machine-learning (ML) approaches.

Contributions \cite{cui_frequency_2024,roberts_continuous-time_2022} predict the frequency dynamics of the entire system using ML targeting control room applications. 
Compared to a TDS of that system, the potential speedup is significant, however, any tractability of internal dynamics is entirely lost.
Considering the subnetwork level, \cite{bossart_acceleration_2025} approximates the dynamics of a subnetwork with a Neural Ordinary Differential Equation (NODE) \cite{chen_neural_2018}, an ML technique that instead of learning the function directly learns the underlying vector field and uses a numerical solver to integrate over the learned vector field. 
This allows for seamless integration with existing numerical methods, as first demonstrated in \cite{xiao_feasibility_2023}. 
However, NODEs generally exhibit problems with learning stiff systems \cite{kim_stiff_2021} by requiring small time steps and any analytical tractability within the system to be approximated is lost as well.

Regarding the single component level, the level of tractability and detail is the highest, which is especially important for protection or converter-driven stability studies.
Thus, several approaches have emerged to improve the modelling of single units.
Starting with ML-based approaches, \cite{misyris_physics-informed_2020} first introduced Physics-Informed-Neural-Networks (PINN) to power systems to predict the dynamics of a single synchronous machine.
PINNs can be understood as neural networks with a soft constraint to adhere to governing physical equations \cite{raissi_physics-informed_2019}, resulting in improved generalizability and requiring less training data compared to previous ML approaches.
Contribution \cite{stiasny_pinnsim_2024} successfully extends the approach from \cite{misyris_physics-informed_2020} to model dynamic devices in an algebraically modelled network while \cite{nadal_scalable_2026} only replaces part of an IBR controller, and \cite{moya_dae-pinn_2023} incorporates PINNs into a differential-algebraic equation (DAE) structure.
However, while yielding great speedup when evaluating the full trajectory at once, PINNs, like other ML-based methods, struggle with generalization, stiff problems, difficult training processes, and, apart from NODEs, cannot be easily interfaced with existing numerical integration methods.
Apart from that, most ML-based publications focus on highly simplified device models, e.g., by ignoring important inner control loops. 

Numerical methods, on the other hand, offer maximum flexibility and generalizability, but are limited in terms of runtime performance.
To overcome this issue, classic MOR techniques aim to reduce the state count while retaining a sufficient level of detail for a given study.
Contribution \cite{luo_spatiotemporal_2014} applies MOR to droop-controlled IBRs, \cite{cossart_novel_2022,caduff_reduced-order_2021} each extend the approach by relying on state residualization, i.e., neglecting certain states justified with SPT. 
However, the approaches in \cite{luo_spatiotemporal_2014,cossart_novel_2022,caduff_reduced-order_2021} only consider the linear small signal regime of IBRs, thus ignoring large-signal aspects, such as limiters which \cite{ajala_model_2022} incorporates by a smooth approximation.
Further, classic MOR works such as \cite{luo_spatiotemporal_2014,cossart_novel_2022,caduff_reduced-order_2021} project the model onto a lower dimensional manifold.
This approach, however, cannot guarantee to remove model stiffness as shown in \cite{muntwiler_stiffness-oriented_2024}, which extends classic MOR to explicitly remove stiff states.

While MOR yields great speedup, the level of detail is undeniably lower as fast inner loops are neglected \cite{caduff_reduced-order_2021} relying on SPT. 
Apart from SPT itself becoming harder to justify \cite{hatziargyriou_definition_2021}, it is doubtful whether neglecting inner loops that might lead to converter-driven stability issues can be justified in an IBR-dominated power system \cite{hatziargyriou_definition_2021,markovic_understanding_2021}. 
Thus, it is imperative to accelerate the TDS of full-order IBR models.

Electromagnetic-Transient (EMT) simulations, on the other hand, do typically neither neglect any control loops nor employ simplified network models but are computationally prohibitively expensive for large system-level studies and do not allow for well-established small-signal analyses \cite{jane-soneira_limitations_2026}. 
Review paper \cite{subedi_review_2021} summarizes recent efforts to enhance the efficiency of such EMT simulations, and the authors of \cite{wang_multiscale_2017,fu_exponential_2019,paull_adaptive-grained_2025} employ exponential integration methods to integrate the stiff, linear part exactly yielding significant speedup.
However, the application of the methods presented therein mostly targets highly detailed hardware in the loop EMT simulations by representing a three-phase signal and excludes limiters or other large-signal behaviour.

This poses a clear gap that this contribution aims to fill.
Building on the concept of exponential integration, the authors hereby introduce a framework for the efficient TDS of full-order, large-signal IBR models in $dq0$-frame with the aim of representing converter-driven stability issues and nonlinear large-signal behaviour.
Thus, this paper's key contributions are
\begin{enumerate}
  \item Developing a quadratic-bilinear representation of modular GFL and GFM IBR models,
  \item Proposing a limiter-aware framework for efficient handling of large-signal characteristics,
  \item Obtaining computational speedup by employing exponential integration methods, and
  \item Validating the proposed framework for GFL and GFM under severe scenarios demonstrating generalization.
\end{enumerate}

The remainder of the paper is organized as follows.
Section \ref{sec:preliminaries} introduces mathematical preliminaries, Section \ref{sec:device_models} the device models that will be learned to improve TDS, Section \ref{sec:methodology} introduces the proposed framework, Section \ref{sec:exp_setup} the experimental setup while Section \ref{sec:results} showcases results and Section \ref{sec:conclusion} concludes with an outline of future work. 
\section{Mathematical Preliminaries}\label{sec:preliminaries}
Consider the initial-value Ordinary Differential Equation (ODE) problem with input $u$ of form
\begin{equation}
  \dot x = f(x,u),\qquad x(t_0)=x_0,\qquad x\in\mathbb{R}^{n},\ u\in\mathbb{R}^{r}
  \label{eq:ode}
\end{equation}
for which a stable equilibrium exists at $(\bar{x}, \bar{u})$ such that $0~=~f(\bar x,\bar u)$.
\textit{Linearizing} around that equilibrium yields the linear state-space model
\begin{equation}
  \begin{gathered}
  \Delta\dot x = J_f\,\Delta x + B_f\,\Delta u, \quad
  J_f = \frac{\partial f}{\partial x}\bigg|_{(\bar x,\bar u)},
  B_f = \frac{\partial f}{\partial u}\bigg|_{(\bar x,\bar u)}
  \end{gathered}
  \label{eq:linearization}
\end{equation}
where $J_f$ is denoted as \textit{Jacobian} and $B_f$ the input matrix.

One important attribute of an ODE of the form in \eqref{eq:ode} is its \textit{stiffness} $\rho$, which can, for example, be defined as the ratio of its maximum to minimum real eigenvalue
\begin{equation}
  \rho = \frac{\max_i \lvert\operatorname{Re}\lambda_i\rvert}{\min_i \lvert\operatorname{Re}\lambda_i\rvert},
  \quad \lambda_i\in\sigma(J_f),\ \operatorname{Re}\lambda_i<0,
  \label{eq:stiffness}
\end{equation}
where $\sigma(J_f)$ defines the spectrum of $J_f$.
Fig. \ref{fig:timescales} (b) provides a visual example for a stiff equation system as visible by the wide spread of time scales where the time scales of outer loop controllers are much slower than, e.g., fast inner loop controllers. 
As visible in \eqref{eq:stiffness}, $\rho$ depends on the operating point at which $J_f$ is derived. 
Consequently, the computational cost of numerical methods depends not only on the ODE system but also on the operating point, which further motivates removing the stiffness-induced step-size limit, as introduced later.

\section{Device Models}\label{sec:device_models}

The objective of the proposed method is to provide a framework 
capable of representing and speeding up the time domain simulation of various IBR realisations. 
Therefore, both grid-following and grid-forming models are implemented as physical baselines with three realisations each, roughly following the notation from \cite{markovic_understanding_2021,pogaku_modeling_2007,wen_analysis_2016}.
Any model's level of detail inevitably determines the level of detail of a subsequent study in which the proposed method is applied. 
To account for converter-driven stability, nonlinear or weak-grid phenomena in sufficient detail, whilst being computationally tractable for larger studies, a full-order switching-averaged model is considered as physical baseline \cite{shah_review_2021}. 

\begin{table}[!h]
  \centering
  \caption{IBR Model tiers hierarchy}
  \label{tab:gf*_models}
  \begin{tabular}{cccc}
    \toprule
         & \texttt{minimal} & \texttt{advanced} & \texttt{industrial} \\
    \midrule
        \textbf{GFL} & pure PI & + FFWD + AD & + limiters \& AWG \\
        \textbf{GFM} & pure PI \& VI & + FFWD & + limiters \& AWG \\
    \bottomrule
  \end{tabular}
\end{table}

\begin{figure*}[!t]
  \centering
  \includegraphics{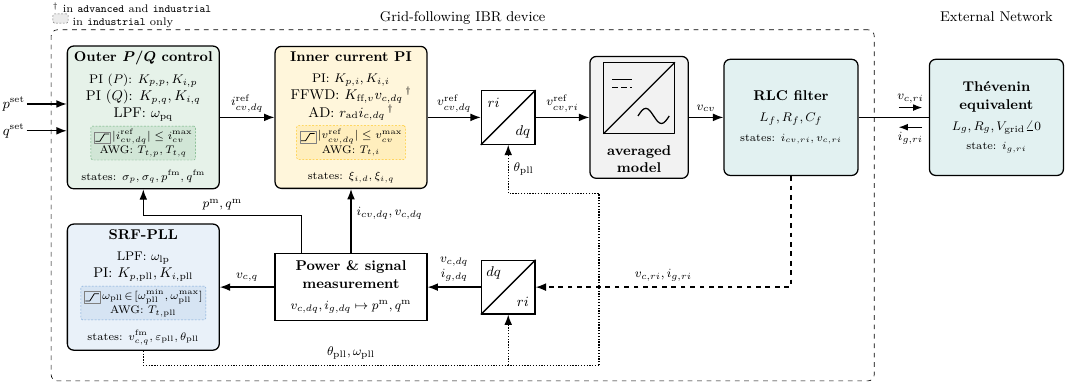}
  \caption{Grid-following device model with states of each block. The dashed line indicates the boundary between the device and the network.}
  \label{fig:gfl_equations}
\end{figure*}

As visible in Table \ref{tab:gf*_models}, the first pillar of the model hierarchy is effectively the minimal working implementation, e.g. pure proportional-integral (PI)
controls (including a virtual impedance (VI) in the case of GFM). 
Then, to test the method for more sophisticated control structures, the model is expanded to \texttt{advanced}, where capacitor voltage feedforward control (FFWD)
and active damping (AD) \cite{pan_capacitor-current-feedback_2014} are added as well. 
Despite the name, \texttt{advanced} can still be considered as an idealized analytical machine. 
Thus, the structure is further extended to also include limiters and anti windup back-calculation (AWG) which leads to the \texttt{industrial} implementation.
The exact realisation for GFL control is visible in Fig. \ref{fig:gfl_equations} and stated below while the detailed GFM structure is omitted for brevity. 

\subsection{Device Notation and Common Preliminaries}
Subscript $_{ri}$ refers to real and imaginary part of variables in the grid-synchronous reference frame rotating at $\Omega_b\omega_{sys}$ where $\Omega_b$ is the base and $\omega_{sys}$ the system frequency while $_{dq}$ refers to direct and quadrature axes of variables in the device rotating synchronous reference frame with $\Omega_b\omega_{pll}$ where $\omega_{pll}$ is the device frequency in the case of GFL.
Superscript $^\mathrm{m}$ refers to a measured variable and $^\mathrm{fm}$ to a filtered measurement.
Superscripts $^\mathrm{set}$ refer to setpoint values, $^\mathrm{ref}$ to reference commands, $^\mathrm{sat}$ to clamped values and $^\mathrm{min}$ or $^\mathrm{max}$ to limit values.

Let us denote the reference frame transformation as 
\begin{align}
    x_{dq} = T(\theta)\,x_{ri}, 
    \quad \text{with} \quad 
    T(\theta) = \begin{bmatrix}\cos\theta & \sin\theta\\ -\sin\theta & \cos\theta\end{bmatrix}
  \label{eq:rot}
\end{align}
where $\theta$ is the angle between the reference frames. 
Active and reactive power can be measured as
\begin{equation}
  p^{\mathrm{m}} = v_{c,r}\,i_{g,r}+v_{c,i}\,i_{g,i},\qquad
  q^{\mathrm{m}} = v_{c,i}\,i_{g,r}-v_{c,r}\,i_{g,i}
  \label{eq:power}
\end{equation}
with $v_c$ representing the capacitor voltage and $i_g$ the grid current.
Models from the \texttt{industrial} class additionally feature limiters realized either as box clamps for scalar variables
\begin{equation}
  \sat(w,\ell^{\mathrm{lo}},\ell^{\mathrm{hi}}) = \min\bigl(\max(w,\ell^{\mathrm{lo}}),\ell^{\mathrm{hi}}\bigr)
  \label{eq:satbox}
\end{equation}
where $w$ is a command signal and $\ell^\mathrm{lo/hi}$ the limits.
Variables in the complex plane are constrained by circular limiters
\begin{equation}
  \sat_{dq}(w_{dq};\ell) = s\,w_{dq},\qquad s=\min\Bigl(1,\ \frac{\ell}{\sqrt{w_d^2+w_q^2}}\Bigr).
  \label{eq:satdq}
\end{equation}
where $w_{dq}$ is a command in $dq$ and $\ell$ the circular limit.
Integrator anti-windup back calculation is realized as
\begin{equation}
  \dot\xi = e + \frac{y^{\mathrm{sat}}-y}{K_i\,T_t}
  \label{eq:awg}
\end{equation}
with $\xi$ being the integrator state, $e$ the control error, $y$ the PI output and $y^\mathrm{sat}$ the clamped output. $K_i$ denotes the integrator gain, $T_t$ the tracking time which is generally set to $T_t = K_p / K_i$ with $K_p$ being the proportional gain.

Terms framed by \advsample{} extend the \texttt{minimal} class by the \texttt{advanced} controller structure and terms boxed \indsample{} by large-signal behaviour defined by the \texttt{industrial} class using saturated signals $y^\mathrm{sat} = y$.
The parameters of each model class can be seen in Table \ref{tab:gf*_params}.

\subsection{Grid-Following Control}\label{sec:grid_following_control}

A Phase-locked loop (PLL) establishes an angle reference by diminishing the $q$-axis component of the low-pass filtered capacitor voltage $v_{c,q}^\mathrm{fm}$ as shown in \eqref{eq:gfl_pll} \cite{markovic_understanding_2021}.
The \texttt{industrial} model class additionally features frequency estimate clamps $[\omega_{pll}^{\min},\omega_{pll}^{\max}]$ and AWG as visible in \eqref{eq:gfl_pll}.
Here, $\theta_{pll}$ describes the PLL angle, $\varepsilon_{pll}$ the PLL integrator state, $\omega_{pll}$ the PLL frequency, $\delta\omega$ the frequency deviation and $K_{p/i,pll}$ the proportional and integral gains of the PI controller.
\begin{empheq}[left=\empheqlbrace]{equation}
  \begin{aligned}
    \dot v_{c,q}^{\mathrm{fm}} &= \omega_{lp}\,\bigl(v_{c,q}-v_{c,q}^{\mathrm{fm}}\bigr)\\
    \delta\omega &= (1-\omega_{sys}) + K_{p,pll}\,v_{c,q}^{\mathrm{fm}} + K_{i,pll}\,\varepsilon_{pll}\\
    \indL{\delta\omega^{\mathrm{sat}}} & \indR{\sat\bigl(\omega_{sys}+\delta\omega,\ \omega_{pll}^{\min},\ \omega_{pll}^{\max}\bigr)-\omega_{sys}}\\
    \dot\varepsilon_{pll} &= v_{c,q}^{\mathrm{fm}} + \ind{\frac{\delta\omega^{\mathrm{sat}}-\delta\omega}{K_{i,pll}\,T_{t,pll}}}\\
    \dot\theta_{pll} &= \Omega_b\,\delta\omega^{\mathrm{sat}},\qquad \omega_{pll} = \omega_{sys}+\delta\omega^{\mathrm{sat}}
  \end{aligned}
  \label{eq:gfl_pll}
\end{empheq}

The outer control loop is implemented as constant setpoint tracker that aligns low-pass filtered measurement signals $p^\mathrm{fm}$ and $q^\mathrm{fm}$ with provided setpoints $p^\mathrm{set}$ and $q^\mathrm{set}$ as described in \eqref{eq:gfl_pq}
where $\omega_{pq}$ denotes the power filter bandwidth, $\sigma_{p/q}$ the integrator states, $K_{p/i,p}$ and $K_{p/i,q}$ the proportional and integral gains. 
The \texttt{industrial} model class extends this control block by current reference limiters and AWG.

\begin{empheq}[left=\empheqlbrace]{equation}
  \begin{aligned}
    \dot p^{\mathrm{fm}} &= \omega_{pq}\,(p^{\mathrm{m}}-p^{\mathrm{fm}}) \\
    \dot q^{\mathrm{fm}} &= \omega_{pq}\,(q^{\mathrm{m}}-q^{\mathrm{fm}}) \\
    i_{cv,d}^{\mathrm{ref}} &= K_{p,p}\,(p^{\mathrm{set}}-p^{\mathrm{fm}}) + K_{i,p}\,\sigma_p\\
    i_{cv,q}^{\mathrm{ref}} &= -\bigl[K_{p,q}\,(q^{\mathrm{set}}-q^{\mathrm{fm}}) + K_{i,q}\,\sigma_q\bigr]\\
    \indL{i_{cv,dq}^{\mathrm{ref,sat}}} & \indR{\sat_{dq}\bigl(i_{cv,dq}^{\mathrm{ref}};\ i_{cv}^{\max}\bigr)}\\
    \dot\sigma_p &= p^{\mathrm{set}}-p^{\mathrm{fm}} + \ind{\frac{i_{cv,d}^{\mathrm{ref,sat}}-i_{cv,d}^{\mathrm{ref}}}{K_{i,p}\,T_{t,p}}}\\
    \dot\sigma_q &= q^{\mathrm{set}}-q^{\mathrm{fm}} - \ind{\frac{i_{cv,q}^{\mathrm{ref,sat}}-i_{cv,q}^{\mathrm{ref}}}{K_{i,q}\,T_{t,q}}}
  \end{aligned}
  \label{eq:gfl_pq}
\end{empheq}

The outer control loop described in \eqref{eq:gfl_pq} yields current references $i_{cv,dq}^\mathrm{ref}$ that are tracked by the inner loops PI control, cf. \eqref{eq:gfl_cc}. 
Here, $e_{i,dq}$ denotes the error between converter current and its setpoint, $K_{p/i,i}$ the currents PI proportional and integral gains, $K_{ff,v}$ the feed-forward gain,  $r_{ad}$ the damping resistance, and frame decoupling terms $\omega_{pll}L_f i_{cv,qd}$.
\texttt{advanced} extends the controller with capacitor voltage FFWD and capacitor current AD \cite{pan_capacitor-current-feedback_2014}, while \texttt{industrial} adds voltage reference limiters and AWG. 

\begin{empheq}[left=\empheqlbrace]{equation}
  \begin{aligned}
    e_{i,dq} &= i_{cv,dq}^{\mathrm{ref,sat}}-i_{cv,dq}\\
    v_{cv,d}^{\mathrm{ref}} &= K_{p,i}\,e_{i,d}+K_{i,i}\,\xi_{i,d}-\omega_{pll}L_f\,i_{cv,q}\\
      &\quad{}+ \adv{K_{ff,v}\,v_{c,d}-r_{ad}\,(i_{cv,d} - i_{g,d})}\\
    v_{cv,q}^{\mathrm{ref}} &= K_{p,i}\,e_{i,q}+K_{i,i}\,\xi_{i,q}+\omega_{pll}L_f\,i_{cv,d}\\
      &\quad{}+ \adv{K_{ff,v}\,v_{c,q}-r_{ad}\,(i_{cv,q} - i_{g,q})}\\
    \indL{v_{cv,dq}^{\mathrm{ref,sat}}} & \indR{\sat_{dq}\bigl(v_{cv,dq}^{\mathrm{ref}};\ v_{cv}^{\max}\bigr)}\\
    \dot\xi_{i,dq} &= e_{i,dq} + \ind{\frac{v_{cv,dq}^{\mathrm{ref,sat}}-v_{cv,dq}^{\mathrm{ref}}}{K_{i,i}\,T_{t,i}}}
  \end{aligned}
  \label{eq:gfl_cc}
\end{empheq}

The output filter is realized as an RLC filter comprising filter capacitance $C_f$, inductance $L_f$ and resistance $R_f$ as depicted in Fig. \ref{fig:gfl_equations} and described by \eqref{eq:lcf}.
\begin{empheq}[left=\empheqlbrace]{equation}
  \begin{aligned}
    \dot i_{cv,r} &= \frac{\Omega_b}{L_f}\bigl(v_{cv,r}-v_{c,r}-R_f\,i_{cv,r}+\omega_{sys}L_f\,i_{cv,i}\bigr)\\
    \dot i_{cv,i} &= \frac{\Omega_b}{L_f}\bigl(v_{cv,i}-v_{c,i}-R_f\,i_{cv,i}-\omega_{sys}L_f\,i_{cv,r}\bigr)\\
    \dot v_{c,r} &= \frac{\Omega_b}{C_f}\bigl(i_{cv,r}-i_{g,r}+\omega_{sys}C_f\,v_{c,i}\bigr)\\
    \dot v_{c,i} &= \frac{\Omega_b}{C_f}\bigl(i_{cv,i}-i_{g,i}-\omega_{sys}C_f\,v_{c,r}\bigr)
  \end{aligned}
  \label{eq:lcf}
\end{empheq}

Together, the GFL model is described by its state vector as $x_\mathrm{GFL}~=~[i_{cv,ri},v_{c,ri},v_{c,q}^{\mathrm{fm}},\varepsilon_{pll},\theta_{pll},\sigma_{p,q},p^{\mathrm{fm}},q^{\mathrm{fm}},\xi_{i,dq}]^{\top}$ with $x_\mathrm{GFL} \in \mathbb{R}^n$, $n=13$.

\subsection{Grid Forming Control}\label{sec:grid_forming_control}
The GFM model comprises outer-loop droop control, inner voltage and current loops and is described by the state vector $x_{GFM}~=~\bigl[i_{cv,ri},v_{c,ri},\xi_{v,dq},\xi_{i,dq},p^{\mathrm{fm}},q^{\mathrm{fm}},\theta,\omega_f\,\bigr]^{\top}\in\mathbb{R}^o$, $o = 12$ with model parameters provided in Table \ref{tab:gf*_params}.
The exact formulation is omitted due to paper length constraints.

\subsection{External Network}\label{sec:ext_network}
The boundary between the model and its environment is drawn after the filter capacitor.
Therefore the Thévenin equivalent comprising a line with inductance $L_g$, resistance $R_g$, and voltage source $V_{grid,ri}$ becomes part of the external network and the GFL model takes the grid current $i_{g,ri}$ and outputs the capacitor voltage $v_{c,ri}$. 
The external network is characterized by its state vector $x_\mathrm{NET} = [i_{g,ri}] \in \mathbb{R}^{m}$, $m=2$ and the line dynamics can be described by \eqref{eq:line}.
\begin{empheq}[left=\empheqlbrace]{equation}
  \begin{aligned}
    \dot i_{g,r} &= \frac{\Omega_b}{L_g}\bigl(v_{c,r}-V_{grid,r}-R_g\,i_{g,r}+\omega_{sys}L_g\,i_{g,i}\bigr)\\
    \dot i_{g,i} &= \frac{\Omega_b}{L_g}\bigl(v_{c,i}-V_{grid,i}-R_g\,i_{g,i}-\omega_{sys}L_g\,i_{g,r}\bigr)
  \end{aligned}
  \label{eq:line}
\end{empheq}
Eq. \eqref{eq:source} describes the grid-voltage source where $\omega_g$ denotes the source frequency and $t_g$ the phasor time.
\begin{equation}
  V_{grid,ri}(t) = T^{-1}\bigl(\Omega_b(\omega_g-\omega_{sys})(t-t_g)\bigr)\,V_{grid,ri}(t_g)
  \label{eq:source}
\end{equation}
 
\section{Proposed Framework}\label{sec:methodology}

\begin{figure}[!h]
  \centering
  \includegraphics{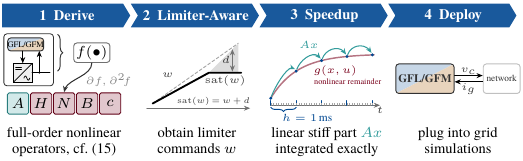}
  \caption{Overview of the proposed framework.}
  \label{fig:method_overview}
\end{figure}

The purpose of this effort is to develop a framework that is capable of speeding up large-signal time domain simulation of different modular IBR implementations by exploiting their theoretical underpinnings as summarized by Fig. \ref{fig:method_overview}.

\subsection{Exploiting Reference Frames}\label{sec:wb_operators}

IBR models as introduced in Section \ref{sec:device_models} are oftentimes described as highly nonlinear, stiff equation systems, and thus nontrivial to simulate efficiently.
However, upon closer examination of the equations defining the model \eqref{eq:gfl_pll}--\eqref{eq:lcf}, the nonlinearities stem from one signal multiplying another in addition to reference frame transformations. 

Taking the elegance of reference frame transformations into account, one can observe that the device controller equations are linear in the device's own $dq$-frame and the remaining nonlinearities can be considered \textit{quadratic-bilinear} \cite{karachalios_framework_2021,safaee_data-driven_2021}.
A quadratic term is the product of two states while a bilinear term is the product of a state with an input signal.
To attain efficient simulation of modular IBR control structures, the model's equations \eqref{eq:gfl_pll}--\eqref{eq:lcf} shall be reformulated as 
\begin{equation}
  \dot x = Ax + \underbrace{H(x\kronc x)}_{\text{quadratic}} + \underbrace{N(x\otimes u_{port})}_{\text{bilinear}} + Bu + c,
  \label{eq:opinf_equation}
\end{equation}
originating from  \textit{Operator Inference} \cite{peherstorfer_data-driven_2016}, which in its default implementation provides a linear least squares fit for quadratic-bilinear systems. 

The matrix $A~\in~\mathbb{R}^{n\times n}$ in \eqref{eq:opinf_equation} represents the linear operator as $\dot{x} = Ax$ with $x \in \mathbb{R}^n$ being the state vector, $B \in \mathbb{R}^{n\times r}$ extends that to include exogenous input signals $u \in \mathbb{R}^r$ and $c \in \mathbb{R}^n$ is a constant offset.
The vector $(x~\kronc~x)~\in~\mathbb{R}^{n(n+1)/2}$ represents the Kronecker products' unique entries of state by state and is parametrized by the operator $H \in \mathbb{R}^{n \times n(n+1)/2}$ to express the quadratic terms.
$(x\otimes u_{port})$ on the other hand denotes the Kronecker product of state by $u_{port} = i_{g,dq}$ and is parametrized by operator $N \in \mathbb{R}^{n \times 2n}$ to include the bilinear terms.
Together, the unknowns of \eqref{eq:opinf_equation} can be expressed by $O = [A H N B c]$.

\begin{figure*}[!b]
  \centering
  \includegraphics[width=\textwidth]{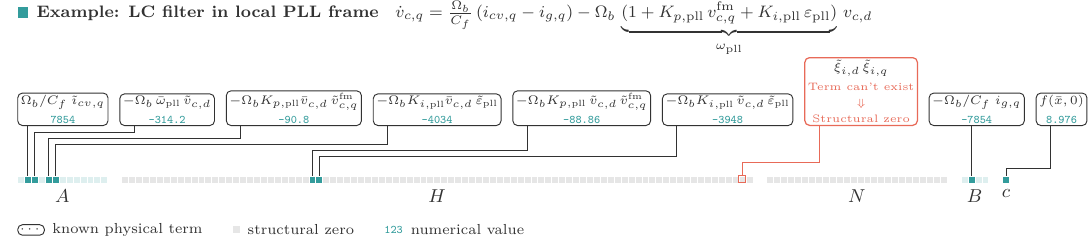}
  \caption{Deriving the capacitor voltage equation $\dot v_{c,q}$ of the GFL \texttt{advanced} model in its local PLL frame into the form of \eqref{eq:opinf_equation}, indicating the physical origin of each non-zero entry, an exemplary structural zero, and the derived numerical values.}
  \label{fig:opinf_row_example}
\end{figure*}

To obtain $O$, a regularized linear least squares regression is typically employed building upon the temporal evolution of state snapshots $X$, their derivatives $\dot{X}$ and inputs $U$ collected via simulation on representative training scenarios. 
This, however, is not required in the white-box simulation setting considered in this manuscript where access to the model's right-hand side (RHS) $f(\bullet)$ is available.
Hence, $A$, $B$ and $c$ can directly be parametrized from the RHS in the device's local $dq$-frame 
\begin{equation}
  A = \frac{\partial f_{dq}}{\partial x}\bigg|_{z_0},
  \qquad
  B = \frac{\partial f_{dq}}{\partial u}\bigg|_{z_0},
  \qquad
  c = f_{dq}(z_0),
  \label{eq:wb_linear}
\end{equation}
where $u=[u_{port};\,u_{sp}]\in\mathbb{R}^r$ collects the grid current and the device control setpoints $u_{sp}$.
The operators are evaluated at $z_0=(\bar x_{dq},0)$ with $z = [x; u_{port}]$ where $\bar{x}$ is the equilibrium.
The quadratic term $H$ is obtained by taking the Hessian $\nabla_x^2$ w.r.t. the state vector $x$ of the model's RHS $f(\bullet)$ 
\begin{equation}
  \bigl[H(\tilde x\kronc\tilde x)\bigr]_i = \frac12\,\tilde x^{\top}\,\nabla_x^2 f_{dq,i}\big|_{z_0}\,\tilde x,
  \label{eq:wb_quad}
\end{equation}
evaluated at $z_0$ where subscript $_i$ is the $i$-th state equation and $\tilde{x} = x - \bar{x}_{dq}$. 
Finally, the bilinear operator $N$ is derived as the second order derivative of the RHS $f(\bullet)$ with regard to the state vector $x$  and port input interactions $u_{port}$,
\begin{equation}
  \bigl[N(\tilde x\otimes u_{port})\bigr]_i = \tilde x^{\top}\,\frac{\partial^2 f_{dq,i}}{\partial x\,\partial u_{port}^{\top}}\bigg|_{z_0}u_{port}.
  \label{eq:wb_bil}
\end{equation}

Given that every row of $f_{dq}$ is a polynomial of at most second order in $z$, contains no product of two inputs, and the setpoints $u_{sp}$ enter affinely, the Hessians in \eqref{eq:wb_quad} and \eqref{eq:wb_bil} are constant.
Consequently, \eqref{eq:wb_linear}--\eqref{eq:wb_bil} are not a local approximation around $z_0$, but reproduce $f_{dq}$ exactly in the form of \eqref{eq:opinf_equation}, with $x$ replaced by the centered state $\tilde x$. 

Beyond being exact, the derived operators are highly sparse, as a term that does not appear in $f_{dq,i}$ has vanishing derivatives and thus a structural zero in $H$ or $N$ as illustrated in Fig. \ref{fig:opinf_row_example} at the example of reformulating the GFL capacitor equation into \eqref{eq:opinf_equation}.
Exploiting this sparsity is crucial, as the dense operators $O$ are of dimensionality $O \in \mathbb{R}^{n \times (n + n(n+1)/2 + 2n + r + 1)}$ leading to expensive matrix multiplications during simulation.
Only when imposing structural zeros, sparse matrix multiplications can be employed and 8 instead of $13\cdot(91+26)=1521$ for GFL (10 instead of $12\cdot(78+24)=1224$ for GFM) terms have to be evaluated during simulation.
Finally, the proposed reformulation of the IBR control equations into \eqref{eq:opinf_equation} must not be understood as a highly specific trick applicable to this very GFL control structure, but rather as a framework capable of reformulating modular GFL and GFM control designs.

\subsection{Limiter-Aware Integration}\label{sec:limiters}
The core problem with representing limiters in any model is that they fundamentally alter the equation system whenever a limit is active. 
Contribution \cite{ajala_model_2022} first treats this problem by smoothly approximating non-smooth limiters, however, this approach might lead to inaccuracies. 
To circumvent this drawback, the proposed method aims to treat limiters in a similar sense as anti-windup back-calculation.
Thus, each clamp is written as its command $w$ plus deficit $d$,
\begin{equation}
  \sat(w) = w + d,\qquad d = \sat(w) - w ,
  \label{eq:lim_def}
\end{equation}
where the deficit $d$ is zero under normal operation, i.e., while the limit is inactive.
Downstream of each clamp, the dynamics are affine in their output, with an exception for the PLL clamp, whose output sets the frame speed and thus multiplies states.
Hence, the \texttt{industrial} device is the \texttt{advanced} one with the deficits $d$ as additional inputs, where the PLL deficit is captured by the bilinear term.
This yields the model class of the \texttt{industrial} device as an extension of \eqref{eq:opinf_equation},
\begin{equation}
  \dot{\tilde x} = A\,\tilde x + H\,(\tilde x\kronc \tilde x) + N\Bigl(\tilde x\otimes\begin{bmatrix}u_{port}\\ d\end{bmatrix}\Bigr)
  + B\begin{bmatrix}u\\ d\end{bmatrix} + c .
  \label{eq:lim_class}
\end{equation}
During simulation, however, the deficits $d$ are not provided by external signals but depend on the models' own state, e.g., whether the model is in current-limiting mode or not.
Therefore, $d$ has to be reconstructed from the models' commands $w_\kappa$, i.e., the signals just before each clamp $\kappa$.
The commands are computed by the same equations defining the model's RHS $f(\bullet)$ (cf. \eqref{eq:gfl_pll}--\eqref{eq:lcf}), which are assumed to be available. 
For instance, the command of the $\kappa$-th limiter $w_\kappa$ and its deficit $d_\kappa$ are computed as 
\begin{equation}
  \begin{aligned}
  w_\kappa ={}& A^w_\kappa\,\tilde x + H^w_\kappa\,(\tilde x\kronc\tilde x) + N^w_\kappa\,(\tilde x\otimes d_{<\kappa})\\
          &+ B^w_\kappa\begin{bmatrix}u\\ d_{<\kappa}\end{bmatrix} + c^w_\kappa,\\
  d_\kappa ={}& \sat_\kappa\bigl(w_\kappa;\ \ell_\kappa\bigr) - w_\kappa,\qquad \kappa = 1,\dots,n_{lim},
  \end{aligned}
  \label{eq:lim_maps}
\end{equation}
where $d_{<\kappa}=[d_1;\dots;d_{\kappa-1}]$ collects the deficits of all prior clamps.
Deficits $d_{<\kappa}$ of prior clamps are collected since a command may contain a signal that was clamped before, e.g., the modulation command of the GFL could contain a clamped current reference.
Thus, the clamps are ordered causally and evaluated one after another.
For example, the first control block depending on $\tilde x$ and $u$ produces $w_1$, yielding $d_1$, which then enters the second control block producing $w_2$ and $d_2$, which continues until all deficits are known and \eqref{eq:lim_class} can be evaluated.
During simulation, the command maps and clamps are evaluated in causal order at every step.

It is important to mention that only command maps are derived while the clamps themselves $\sat_\kappa$ with their respective limits $\ell_\kappa$ are applied exactly and are thus not approximated.

\subsection{Exponential Integration}
The pathway to efficient simulation of IBR models is exponential integration of the \textit{semilinear} structure obtained with \eqref{eq:opinf_equation} (or \eqref{eq:lim_class} for \texttt{industrial} devices). 
This reformulated model is \textit{semilinear} in the sense that it can be naturally split into a linear and nonlinear part as denoted in \eqref{eq:ei_semilinear} in a more general form,
\begin{equation}
  \dot x = L\,x + g(x,u),
  \label{eq:ei_semilinear}
\end{equation}
where $L = A$ is the linear and $g = H\,(x\kronc x) + N\,(x\otimes u_{port}) + B\,u + c$ the nonlinear part. 
As clearly visible, the semilinear structure is naturally obtained from the form provided by \eqref{eq:opinf_equation} (or \eqref{eq:lim_class}) in opposition to related contributions by \cite{wang_multiscale_2017,fu_exponential_2019} and following efforts where the semilinearity is procured by local linearization around an operating point and computing the nonlinear remainder. 
The proposed approach of exploiting the natural semilinear structure has the clear advantage that it does not need to be re-evaluated along the trajectory, thus saving expensive compute.

A semilinear structure as introduced in \eqref{eq:ei_semilinear} is generally exploited by exponential integrators~\cite{CoxMatthews2002,HochbruckOstermann2010}.
Assuming a step of size $h$, and the input signal held constant over that step $u(t_n)=u_n$ for $t\in[t_n,t_n+h)$, the variation-of-constants formula gives the exact solution of \eqref{eq:ei_semilinear} over one step,
\begin{equation}
  x(t_n+h) = e^{hL}\,x_n + \int_0^h e^{(h-\tau)L}\,g\bigl(x(t_n+\tau),u_n\bigr)\,\mathrm{d}\tau.
  \label{eq:ei_voc}
\end{equation}
In fact, with the stiffness assumed to reside predominantly in the linear part, it is thus propagated exactly by the matrix exponential $e^{hL}$, and only the integral over the nonlinear part has to be approximated.
Such assumption relies on the fact that fast filter and inner control loop equations are mostly linear.

The proposed method employs two such integrators that are introduced hereinafter:
\subsubsection{Exponential Euler scheme}
As a baseline exponential scheme, the \textit{Exponential Euler} (ETD1) \cite{CoxMatthews2002} can be understood as the exponential version of a general Euler integrator that holds $g$ fixed at the beginning of the step as written in \eqref{eq:ei_ee},
\begin{equation}
  x_{n+1} = E\,x_n + h\varphi_1\,g(x_n,u_n),\qquad E = e^{hL},
  \label{eq:ei_ee}
\end{equation}
with $\varphi_1(hL) = (e^{hL} -1)/(hL)$.

\subsubsection{Exponential Runge--Kutta scheme}\label{sec:exp_integration}
The second-order \textit{exponential Runge--Kutta} scheme (ETDRK2) \cite{CoxMatthews2002} is to be viewed as the exponential version of a Runge-Kutta scheme that uses \eqref{eq:ei_ee} as predictor $a$ and corrects it with a linear interpolation of $g$ between $x_n$ and $a$,
\begin{equation}
  \begin{aligned}
      x_{n+1} &= a + h\varphi_2\,\bigl(g(a,u_n)-g(x_n,u_n)\bigr),\\
      a &= E\,x_n + h\varphi_1\,g(x_n,u_n),\qquad E = e^{hL}, 
  \end{aligned}
   \label{eq:ei_etd2}
\end{equation}
at the cost of one additional evaluation of $g$ per step.
Here, $\varphi_2(hL)=(e^{hL}-hL-1)/(hL)^2$.
For a constant $g$, both schemes are exact for any $h$, so the step size is no longer bounded by the stiffness of $L$ but only by how fast $g$ varies along the trajectory.
Since $L$ and $h$ are fixed, $E$, $h\varphi_1$ and $h\varphi_2$ are precomputed leading to a highly efficient implementation.

\paragraph*{Operating point-specific treatment}
The remainder $g$ might still carry the linear part of the quadratic and bilinear terms around the operating point, i.e., an undesired contribution to the stiffness of $g$.
Therefore, the Jacobian $J=\partial g/\partial x$ at the initial equilibrium is removed from the nonlinear part and introduced to the exactly integrated part,
\begin{equation}
  \dot x = \underbrace{(L+J)}_{L'}x + \bigl(g(x,u) - J\,x\bigr).
  \label{eq:jac_split}
\end{equation}
This proposed extension from ETD1 and ETDRK2 presented here in \eqref{eq:jac_split} changes $E$, $\varphi_1$, and $\varphi_2$ to $E' = e^{hL'}$, $\varphi_1' = \varphi_1(hL')$, and $\varphi_2' = \varphi_2(hL')$, respectively. 
Consequently, the schemes presented in \eqref{eq:ei_ee} and \eqref{eq:ei_etd2} evaluated at $L'=L+J$ and $\tilde E = E'-h\varphi_1'J$, $K = h\varphi_2'J$, are updated to the expression in \eqref{eq:jac_ee} for the ETD1 scheme which is then denoted as the ETD1+J scheme
\begin{equation}
  x_{n+1} = \tilde E\,x_n + h\varphi_1'\,g(x_n,u_n).
  \label{eq:jac_ee}
\end{equation}
and \eqref{eq:jac_etd2} for the ETDRK2 scheme with the additional refactoring of the Jacobian matrix, now named ETDRK2+J.
\begin{equation}
  \begin{aligned}
    x_{n+1} &= a + h\varphi_2'\bigl(g(a,u_n)-g(x_n,u_n)\bigr) - K\,(a-x_n)\\
    a &= \tilde E\,x_n + h\varphi_1'\,g(x_n,u_n)
  \end{aligned}
  \label{eq:jac_etd2}
\end{equation}

Together, four variants for exponential integrators, namely ETD1(+J) and ETDRK2(+J), are presented to exploit the natural semilinearity of the system presented in \eqref{eq:opinf_equation}.
Treating the linear part, that typically contains the majority of the models' stiffness, via exact integration allows the integrator to choose the timestep based on the slowly varying nonlinear remainder while keeping high-frequency level of detail.

\section{Experimental Setup}\label{sec:exp_setup}

\subsection{Network Integration}\label{sec:nw_integration}
Device models derived in the proposed framework must generalize well over unseen grid conditions in order to allow for ``plug-and-play'' placement in actual network models.
Therefore the models' boundary has been chosen to represent the device only, i.e., every state except the line current, cf. \ref{sec:device_models}.
However, for the single-device experiments that are conducted in this contribution to be able to exploit the benefits of exponential integration as introduced in \ref{sec:exp_integration}, the Thévenin grid environment defined in \ref{sec:ext_network} demands to be reformulated into semilinear form as well. 
The detailed process has been omitted due to paper length constraints.

\subsection{Experimental Design, Implementation \& Reproducibility}\label{sec:implementation}
All tests are conducted with an Intel Core i7-12800H, and \SI{64}{GB} of memory under Ubuntu 24.04, using Julia 1.12.4 with a single Julia and BLAS thread.
For reproducible timings, every run is pinned to one performance core whose clock is fixed at its base frequency of \SI{1.8}{GHz} to avoid thermal drift and throttling.
The accuracy reference is the full physical baseline model solved with the high-precision (HP) solver \texttt{Vern9} ($\text{rtol}= 10^{-13}$ and $\text{atol} = 10^{-14}$), while the runtime references are \texttt{Tsit5} and \texttt{Rodas5P} at $10^{-7}/10^{-9}$, and \texttt{Rodas5P} at $10^{-3}/10^{-6}$.
\texttt{Tsit5} is an explicit Runge-Kutta scheme and \texttt{Rodas5P} is an implicit Rosenbrock scheme, both of fifth-order.
Accuracy is measured by the normalized root-mean-square error (NRMSE) of every state against the reference, peak-to-peak normalized by the state's range in the reference trajectory, and reported as the mean over all states.
In order to accurately measure the runtime, ten solve passes are conducted in random order of which the median is reported and the speedup is computed as the fraction of median physical baseline time to median model time.
All runtime measures include both the device and Thévenin environment.

To test the performance of the proposed framework, nine test cases are introduced, ranked by their severity, as listed in Table \ref{tab:test_cases}. Table \ref{tab:experiment_dof} provides an overview over the degrees of freedom along which the experiments were intervened.
Finally, Table \ref{tab:gf*_params} shows the parametrizations of the different GFL and GFM implementations where the \texttt{industrial} model class uses the gain parameters from \texttt{advanced}.

\begin{table}[!t]
  \centering
  \caption{Test cases, ranked by severity}
  \label{tab:test_cases}
  \footnotesize
  \setlength{\tabcolsep}{4pt}
  \begin{tabular}{@{}cllc@{}}
    \toprule
      & Test case            & Event (pu)                                         & SCR, X/R \\
    \midrule
    1 & $P$ step             & $p^{\mathrm{set}}$: 0.6$\,\to\,$0.9                & --       \\
    2 & $Q$ step             & $q^{\mathrm{set}}$: 0$\,\to\,$0.15                 & --       \\
    3 & $P$ step, weak grid  & $p^{\mathrm{set}}$: 0.8$\,\to\,$1.0                & 5, 2     \\
    4 & Large $P$ step       & $p^{\mathrm{set}}$: 0.2$\,\to\,$1.0                & 2.5, 1.5 \\
    5 & Large $P$ step       & $p^{\mathrm{set}}$: 0.2$\,\to\,$1.0                & 1.5, 1.0 \\
    6 & Voltage sag          & $V_{grid}$: 1.0$\,\to\,$0.85                       & --       \\
    7 & Phase jump           & $\angle V_{grid}$: $+$\ang{20}                     & --       \\
    8 & Frequency step       & $\omega_g$: 1.0$\,\to\,$0.994 (\SI{-0.3}{Hz})      & --       \\
    9 & Fault                & $V_{grid}$: 0.5 for \SI{150}{ms}                   & --       \\
    \bottomrule
  \end{tabular}\\[2pt]
  \parbox{0.82\columnwidth}{\scriptsize Unless stated: $p^{\mathrm{set}} = 0.8$, $q^{\mathrm{set}} = 0$,
  nominal grid (SCR 9.6, X/R 3.6)}
\end{table}

\begin{table}[!t]
  \centering
  \caption{Degrees of freedom of the experiments}
  \label{tab:experiment_dof}
  \footnotesize
  \renewcommand{\arraystretch}{1.2}
  \begin{tabular}{@{}l >{\raggedright\arraybackslash}p{5.6cm}@{}}
    \toprule
    Degree of freedom & Values \\
    \midrule
    Device            & GFL, GFM \\
    Control structure & \texttt{minimal}, \texttt{advanced}, \texttt{industrial} (cf. \ref{sec:device_models})\\
    Operator fit      & Proposed Framework, Data-Driven (Sec.~\ref{sec:wb_operators})\\
    Integrator        & ETDRK2(+J), ETD1(+J) (Sec.~\ref{sec:exp_integration}) \\
    Step size $h$     & \SI{1}{ms} for all; \SI{0.5}{ms} for ETDRK2+J \& ETD1+J \\
    \bottomrule
  \end{tabular}
\end{table}

\begin{table}[!t]
  \centering
  \scriptsize
  \setlength{\tabcolsep}{1.6pt}
  \renewcommand{\arraystretch}{1.05}
  \caption{GFL (left) and GFM (right) parameters, pu unless stated}
  \label{tab:gf*_params}
  \begin{minipage}[t]{0.485\columnwidth}
  \centering
  \begin{tabular}[t]{@{}lc!{\tabdash}c@{}}
    \multicolumn{3}{c}{\textbf{GFL}} \\
    \toprule
    & \multicolumn{1}{c}{\texttt{minimal}} & \texttt{advanced} \\
    \midrule
    $\Omega_b$ (rad/s) & \multicolumn{2}{c}{$2\pi\cdot 50$} \\
    $\omega_{sys}$, $\omega_g$ & \multicolumn{2}{c}{1, 1} \\
    $V_{grid,r}$, $V_{grid,i}$ & \multicolumn{2}{c}{1, 0} \\
    $p^{\mathrm{set}}$, $q^{\mathrm{set}}$ & \multicolumn{2}{c}{0.8, 0} \\
    $L_f$, $R_f$, $C_f$ & \multicolumn{2}{c}{0.10, 0.005, 0.040} \\
    $L_g$, $R_g$ & \multicolumn{2}{c}{0.10, 0.028} \\
    $K_{p,i}$ & 0.6 & 0.5 \\
    $K_{i,i}$ & 9.425 & 7.854 \\
    $K_{ff,v}$, $r_{ad}$ & 0, 0 & 0.5, 0.5 \\
    $K_{p,pll}$ & 0.1414 & 0.2828 \\
    $K_{i,pll}$ & 3.142 & 12.57 \\
    $\omega_{lp}$ (rad/s) & 300 & 500 \\
    $\omega_{pq}$ (rad/s) & 300 & 500 \\
    $K_{p,p}=K_{p,q}$ & 0.8333 & 0.8 \\
    $K_{i,p}=K_{i,q}$ & 250 & 400 \\
    \midrule
    \multicolumn{3}{@{}l}{\texttt{industrial}: \texttt{advanced} $+$} \\
    $i_{cv}^{\max}$, $v_{cv}^{\max}$ & \multicolumn{2}{c}{1.2, 1.2} \\
    $\omega_{pll}^{\min}$, $\omega_{pll}^{\max}$ & \multicolumn{2}{c}{0.9, 1.1} \\
    $T_{t,pll}$ (s) & \multicolumn{2}{c}{0.0225} \\
    $T_{t,p}=T_{t,q}$ (s) & \multicolumn{2}{c}{0.002} \\
    $T_{t,i}$ (s) & \multicolumn{2}{c}{0.0637} \\
    \bottomrule
  \end{tabular}
  \end{minipage}\hfill\vrule\hfill
  \begin{minipage}[t]{0.485\columnwidth}
  \centering
  \begin{tabular}[t]{@{}lc!{\tabdash}c@{}}
    \multicolumn{3}{c}{\textbf{GFM}} \\
    \toprule
    & \multicolumn{1}{c}{\texttt{minimal}} & \texttt{advanced} \\
    \midrule
    $\Omega_b$ (rad/s) & \multicolumn{2}{c}{$2\pi\cdot 50$} \\
    $\omega_{sys}$, $\omega_g$, $\omega^{\mathrm{set}}$ & \multicolumn{2}{c}{1, 1, 1} \\
    $V_{grid,r}$, $V_{grid,i}$ & \multicolumn{2}{c}{1, 0} \\
    $p^{\mathrm{set}}$, $q^{\mathrm{set}}$, $v^{\mathrm{set}}$ & \multicolumn{2}{c}{0.8, 0, 1} \\
    $L_f$, $R_f$, $C_f$ & \multicolumn{2}{c}{0.15, 0.005, 0.066} \\
    $L_g$, $R_g$ & \multicolumn{2}{c}{0.10, 0.028} \\
    $m_p$, $n_q$ & \multicolumn{2}{c}{0.02, 0.001} \\
    $\omega_{pq}$ (rad/s) & \multicolumn{2}{c}{150} \\
    $T_\omega$ (s) & \multicolumn{2}{c}{0.005} \\
    $K_{p,v}$ & \multicolumn{2}{c}{0.5252} \\
    $K_{p,i}$, $K_{i,i}$ & \multicolumn{2}{c}{0.6, 6.283} \\
    $K_{i,v}$ & 105.0 & 21.01 \\
    $K_{ff,v}$, $K_{ff,i}$ & 0, 0 & 0.5, 0.9 \\
    $r_v$, $x_v$ & 0.1, 0.3 & 0.08, 0.24 \\
    \multicolumn{3}{c}{} \\
    \midrule
    \multicolumn{3}{@{}l}{\texttt{industrial}: \texttt{advanced} $+$} \\
    $p^{\max}$ & \multicolumn{2}{c}{1.0} \\
    $i_{cv}^{\max}$, $v_{cv}^{\max}$ & \multicolumn{2}{c}{1.2, 1.2} \\
    $v_{c,mag}^{\min}$, $v_{c,mag}^{\max}$ & \multicolumn{2}{c}{0.9, 1.1} \\
    $T_{t,v}$ (s) & \multicolumn{2}{c}{0.025} \\
    $T_{t,i}$ (s) & \multicolumn{2}{c}{0.0955} \\
    \bottomrule
  \end{tabular}
  \end{minipage}
\end{table}
 
\section{Results}\label{sec:results}

This section provides insights into the performance of the proposed framework in terms of both computational cost and accuracy, where the experimental setup is provided in \ref{sec:implementation}.

\subsection{Quantitative Results}\label{sec:quant_results}
\begin{figure*}[!t]
  \centering
  \includegraphics[width=0.985\textwidth]{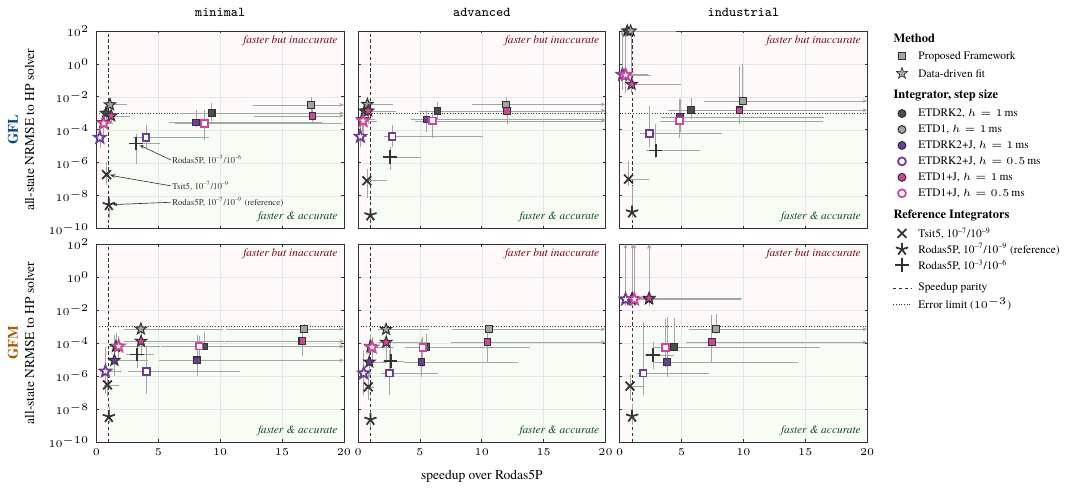}
  \caption{\textbf{Accuracy against speedup} of every configuration, showing GFL (top) and GFM (bottom) for the
  three control structures. Speedup is compared to Rodas5P ($\text{rtol}=10^{-7}$, $\text{atol}=10^{-9}$), accuracy to the all-state
  NRMSE to the high-precision (HP) solution (Vern9, $10^{-13}/10^{-14}$). Markers indicate the median over the nine
  test cases, bars their range (a cropped range is depicted by the gray arrow), and speedups are the median over ten timing passes.}
  \label{fig:overview_rodas5p}
\end{figure*}

Fig. \ref{fig:overview_rodas5p} provides an overview of the models' runtime performance and accuracy for the \texttt{minimal}, \texttt{advanced}, and \texttt{industrial} implementations of both GFL and GFM where the speedup is compared to \texttt{Rodas5P}, a highly efficient solver specialized in stiff ODEs.
As visible in Fig. \ref{fig:overview_rodas5p}, models relying on the data-driven fit (which is the default implementation of \eqref{eq:opinf_equation}, cf. Section \ref{sec:wb_operators}) are neither competitive in terms of accuracy nor computational performance.
Only models derived with the proposed framework can accurately and efficiently simulate all six controller structures with their performance only depending on the integrator and the step size employed.
Considering the integrators presented in \ref{sec:exp_integration}, Fig. \ref{fig:overview_rodas5p} leads to the conclusion that exponential Euler (ETD1) is generally faster than exponential Runge-Kutta (ETDRK2), but less accurate. 
Inspecting the formulation of ETD1 in \eqref{eq:ei_ee} and ETDRK2 in \eqref{eq:ei_etd2}, this should be of no surprise as ETDRK2 requires additional evaluations per step, leading to a longer duration per time step but also to higher accuracy.
Adding Jacobian information (+J) of the initial operating point improves the accuracy for both ETD1 and ETDRK2 at the cost of a slightly longer runtime for ETDRK2 with the latter originating from one additional required matrix-vector product. 
The improved accuracy stems from the fact that adding Jacobian information to the linear part reduces the error of the nonlinear part which mostly comes from fast varying stiff remainders in the nonlinear part that the Jacobian refactorization removes, as explained in Section \ref{sec:exp_integration}.
The impact of the time step $h$ behaves as expected: A smaller $h$ generally results in lower error but also lower speedup.

\begin{figure}[!b]
  \centering
  \includegraphics[width=0.94\columnwidth]{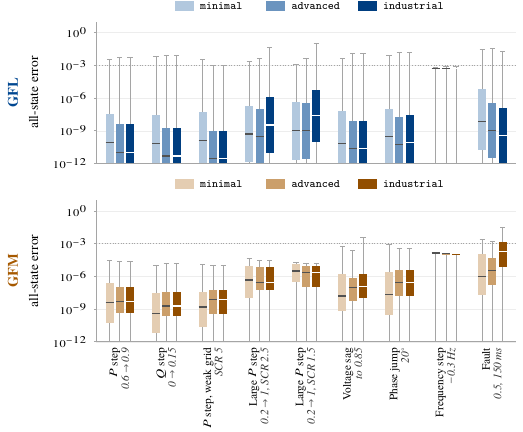}
  \caption{\textbf{All-state error over time for the test cases} between the models derived with the proposed framework and the HP solution from the event to the
  end, per control structure, integrated with ETDRK2+J at $h=\SI{1}{ms}$.}
  \label{fig:events_box_configs}
\end{figure}

Fig. \ref{fig:events_box_configs} allows for a closer inspection of the proposed method's accuracy.
As clearly visible, the error over time is uniformly low, i.e., the models derived for the different implementations of both GFL and GFM agree with the HP solution.
However, Fig. \ref{fig:events_box_configs} must not be misread as indicating that the \texttt{minimal} and \texttt{advanced} models without any limiter handling score better in terms of accuracy than the \texttt{industrial} models in saturated test cases, e.g. the fault case. 
This stems from the fact that their respective physical baseline models do not have limiters, i.e., might yield physically infeasible commands that the models then simply follow, which will be thoroughly discussed with qualitative examples in \ref{sec:qual_results}.
Together, the findings from Fig. \ref{fig:overview_rodas5p} and Fig. \ref{fig:events_box_configs} strongly demonstrate the proposed framework's ability to provide both speedup and accuracy in diverse test cases. 

\subsection{Qualitative Results}\label{sec:qual_results}
\begin{figure}[!t]
  \centering
  \includegraphics{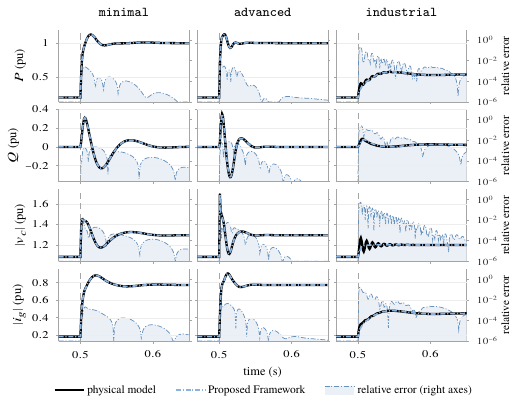}
  \caption{\textbf{Large GFL $\mathbf{P}$ step on a very weak grid} ($P$ 0.2$\,\to\,$1\,pu, SCR 1.5) comparing the physical baseline model (black) and
  the proposed framework for the respective controller structure integrated with ETDRK2+J at $h=\SI{1}{ms}$.}
  \label{fig:panels_gfl_weak_extreme}
\end{figure}

\begin{figure}[!t]
  \centering
  \includegraphics{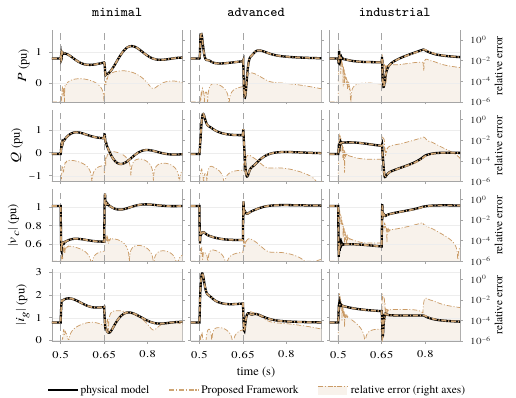}
  \caption{\textbf{GFM network fault scenario} (residual voltage of 0.5\,pu for \SI{150}{ms}) comparing the physical baseline model (black) and
  the proposed framework for the respective controller structure integrated with ETDRK2+J at $h=\SI{1}{ms}$.}
  \label{fig:panels_gfm_fault}
\end{figure}

Fig. \ref{fig:panels_gfl_weak_extreme} and Fig. \ref{fig:panels_gfm_fault} provide qualitative results based on the time-domain response of two test cases, a large $P$ step in a very weak and resistive grid for GFL, and a network fault for GFM, respectively.
As the overall low errors presented in \ref{sec:quant_results} suggest, both GFL and GFM in each unlimited controller variant accurately agree with each physical baseline HP trajectory. 
However, the unlimited control structures in both Fig. \ref{fig:panels_gfl_weak_extreme} and Fig. \ref{fig:panels_gfm_fault} expose excessive controller overshoot, e.g. the GFL converter voltage $|v_c|$ goes to \SI{1.7}{pu} and the GFM grid current $|i_g|$ even to \SI{3}{pu}. 
The \texttt{industrial} physical baseline models displayed in each plot's right column limit this behaviour and the efficient limiter-aware structure formulated in Section \ref{sec:limiters} provides a both fast and accurate representation for limited scenarios.
The qualitative agreement in addition to the errors presented in Fig. \ref{fig:overview_rodas5p} and \ref{fig:events_box_configs} between the HP reference solution and models' trajectory obtained with the proposed framework clearly demonstrates the efficacy of this method.

\begin{figure}[!t]
  \centering
  \includegraphics{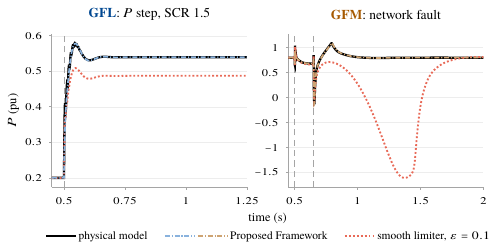}
  \caption{\textbf{Exact limiters vs. smooth limiter approximation} with the latter adopted from \cite{ajala_model_2022} at $\varepsilon = 0.1$, comparing the physical baseline model, the proposed framework integrated with ETDRK2+J at $h=\SI{1}{ms}$ and the physical model with smoothed limiters of the \texttt{industrial} GFL and GFM models.}
  \label{fig:smooth_limiter_comparison}
\end{figure}

\subsection{Comparison with Limiter Approximation}

Finally, Fig. \ref{fig:smooth_limiter_comparison} compares the limiter-aware treatment of Section \ref{sec:limiters}, in which only command maps are derived while limiters are applied exactly, with the smooth approximation as first proposed in \cite{ajala_model_2022}, by replacing each circular clamp with the approximation
\begin{equation}
  \sat(w)\approx -w \varepsilon \ln\Bigl(e^{-1/\varepsilon} + e^{-\ell/(\varepsilon \|w\|)}\Bigr),
  \label{eq:smooth_limiter}
\end{equation}
with $\varepsilon = 0.1$ as in \cite{ajala_model_2022}.
Eq. \eqref{eq:smooth_limiter} is applied to all limiters of the full-order \texttt{industrial} GFL and GFM models exactly as proposed, including the anti-windup.
While the approximation is certainly accurate for small perturbations, its validity is questionable during larger events as the ones shown in Fig. \ref{fig:smooth_limiter_comparison}, displaying the large $P$ step on a very weak and resistive grid for GFL and the network fault scenario for the GFM.
As clearly visible, the GFL $P$ step results in a wrong constant offset and the GFM fault case even loses synchronism when approximating the limiters. 
The proposed limiter-aware treatment, on the other hand, remains accurate in both cases. This demonstrates that the exact evaluation of the devices' limiters is imperative for large-signal studies.
 
\section{Conclusion}\label{sec:conclusion}

The proposed framework successfully accelerates the time-domain simulation of IBRs in $dq0$ reference frame while adhering to nonlinear large-signal characteristics such as representing limiters and integrator saturation. 
Furthermore, the adaptivity is demonstrated as the proposed method is capable of speeding up different modular implementations of IBR control, namely grid-following, and grid-forming, each in different levels of controller detail. 
Over all control structures and test cases, ETDRK2+J at $h=\SI{1}{ms}$ achieves a median speedup of \num{7.22}$\times$ at a median error of \num{4.15e-4} for the GFL and of \num{5.68}$\times$ at \num{8.80e-6} for the GFM.

Contrary to classic model-order reduction techniques, the speedup is not achieved by local linearization and reduction of the model order at the cost of neglecting important modes, but rather by exploiting the models' underlying quadratic-bilinear structure and integration using exponential integration methods.
The proposed framework has shown to be both fast and accurate while generalizing well across various test scenarios, opposing existing machine learning approaches.

Future endeavour will address scaling the proposed method to larger networks and conducting large-scale dynamic studies that this method intends to enable to better understand the large-signal characteristics of low-inertia power systems.

\section*{Acknowledgment}
The authors would like to express their gratitude towards Adolfo Anta for valuable comments, and discussions throughout the ideation of the manuscript and feedback.

During the preparation of this work, the authors used Claude Code to partially generate the experimental code, as well as for visualizations and language checks. After using this tool, the authors reviewed and edited the content as needed and take full responsibility for the content of the publication.

\makeatletter
\let\ibr@endthebibliography\endthebibliography
\def\endthebibliography{\ifnum\c@enumiv=\z@\item[]\fi\ibr@endthebibliography}
\makeatother
\bibliographystyle{IEEEtran}

\end{document}